\documentclass[runningheads]{llncs}
\usepackage[T1]{fontenc}
\usepackage{graphicx}
\usepackage{url}
\usepackage{amsmath}
\usepackage{amssymb}
\usepackage{todonotes}
\usepackage[colorlinks=true, linkcolor=blue, citecolor=black, urlcolor=black]{hyperref}
\usepackage{appendix}
\usepackage{microtype}
\usepackage{booktabs}
\usepackage{orcidlink}

\begin{document}
%
\title{Visualizing Probabilistic Model Checking: An Interactive Framework for CTMCs}
\titlerunning{CTMC Visualization Framework}
%
%
\author{
Ishara Mawelle Kankanamge\inst{1}\orcidlink{0009-0003-2459-0877} \and
Joshua Jeppson\inst{1}\orcidlink{0000-0002-4177-7604} \and
Bingqing Hu\inst{1}\orcidlink{0009-0006-5933-6141} \and \\
Landon Taylor\inst{1}\orcidlink{0000-0002-4071-3625} \and
Zhen Zhang\inst{1}\orcidlink{0000-0002-8269-9489} \and \\
Yihao Sun\inst{1}\orcidlink{0000-0003-0946-2511} \and
Steve Petruzza\inst{1}\orcidlink{0000-0002-2649-1595}
}
\authorrunning{I. Kankanamge et al.}
%
\institute{Utah State University, Utah, USA}
\maketitle              
\begin{abstract}

Although \emph{Probabilistic Model Checking} (PMC) tools like PRISM and Storm enable precise numerical analysis of \emph{Population CTMCs}, interpreting the results remains challenging. Existing tools primarily provide static numerical outputs, offering limited support for spatial model exploration or diagnostic reasoning across high-dimensional state spaces. To address this, we present an interactive visual analytics framework specifically tailored for Population CTMCs. Our tool directly ingests structural and transient data from model checkers and links formal verification results to the underlying spatiotemporal system dynamics. The framework supports coordinated visual views, including low-dimensional state-space embeddings to map topology, visual state-space summaries, and parallel coordinate projections for multivariate filtering. Synchronized by a global timeline controller, these views enable users to track how probabilistic behavior and transition structures evolve continuously over time. We demonstrate the tool's utility through three exploratory use cases, illustrating how time-synchronized, multi-view visualization provides an effective diagnostic environment for evaluating and debugging state-space abstraction refinements in complex stochastic systems.

\keywords{Probabilistic Model Checking
\and CTMC \and Visual Analytics \and High Dimensional Visualization}
\end{abstract}
\section{Introduction}

\emph{Probabilistic model checking} (PMC) is an automated formal-verification technique for computing and verifying quantitative properties of stochastic models \cite{baier2008principles,Kwiatkowska2011}. Although \emph{continuous-time Markov chains} (CTMCs) are the dominant modeling formalism in these domains \cite{Kwiatkowska2007}, interpreting the raw numerical outputs generated by PMC engines remains challenging. As models scale, they introduce massive state spaces with high-dimensional variables, and their behavior is governed by probability distributions that evolve continuously over time. Because existing PMC tools primarily expose these numerical results as static numbers, researchers frequently struggle to build intuition about model behavior, debug underlying assumptions, or understand how formal verification outcomes emerge from state-level dynamics. These limitations are particularly pronounced in exploratory modeling, where interactive visual inspection is essential.

This interpretability gap is particularly severe in some domains such as synthetic biology, where state-space explosion frequently prevents direct verification due to computation cost. Further, counterexample generation for CTMCs quickly becomes intractable. While approximate approaches have been proposed (e.g., in~\cite{Han_Providing_2007}), to our knowledge, no counterexample generation tool exists for CTMC transient analysis. To mitigate this, researchers rely on state-space abstraction and refinement techniques. However, fully automated refinement algorithms are often insufficient for complex models, necessitating a ``human-in-the-loop'' approach where domain experts manually evaluate and guide the abstraction process. Interactive visualization can support this diagnosis by linking transient probability distributions, transition behavior, and state-variable ranges. These coordinated views help analysts investigate discrepancies and use their knowledge of the model to select candidate regions for refinement

To bridge this gap, we present a novel visual analytics framework designed specifically for \emph{Markov Population Processes} (or \emph{Population CTMCs}) \cite{Michaelides2019}. Our framework directly links PMC engine results to underlying system dynamics. It integrates specific coordinated views optimized for stochastic data: low-dimensional manifold embeddings (e.g., t-SNE, UMAP) to reveal global transition topologies, \emph{Parallel Coordinates Plots} (PCPs) for exact multivariate filtering, and a global timeline controller to animate the continuous flow of transient probability mass.

\begin{flushleft}In summary, our main contributions are: \end{flushleft}
\begin{itemize}
    \item A unified visual analytics framework for Population CTMCs that bridges the gap between formal verification and interactive exploration by integrating an automated data-extraction backend with a coordinated, time-synchronized visualization dashboard.
    \item A visually guided, human-in-the-loop diagnostic workflow for evaluating and refining state-space abstractions, empowering domain experts to actively debug state dynamics.
    \item Empirical validation of this framework and workflow across multiple stochastic systems, including the \textit{Genetic Toggle Switch} \cite{Madsen2014} and the \textit{Cyclic Server Polling System} \cite{PRISM-Polling}.
\end{itemize}

\section{Background \& Related Work}

\paragraph{Markov Population Processes \& PMC}
In PMC, \emph{continuous-time Markov chains} (CTMCs) are the core formalism for systems whose behavior evolves stochastically over continuous time. Verification properties are often specified in \emph{Continuous Stochastic Logic} (CSL) \cite{Baier2003}, allowing for time-bounded reachability queries, such as $P_{=?}[F_{\le 100} (\textit{target})]$. While state-of-the-art model checkers like PRISM \cite{Kwiatkowska2002prism} and Storm \cite{dehnert2017storm} compute these transient probability distributions with high precision, general CTMCs are typically represented as arbitrary, unstructured graphs. To bridge the gap between abstract formal verification and visual exploration, our framework focuses specifically on the established class of \emph{Markov Population Processes} (or \emph{Population CTMCs}) \cite{Michaelides2019}. In these systems(such as \emph{Chemical Reaction Networks} (CRNs) \cite{Anderson2011} and \emph{Stochastic Petri Nets} (SPNs) \cite{marsan1995modelling}) every state is represented as a factored vector of discrete variables mapped onto an $N$-dimensional integer lattice ($\mathbb{Z}^n$). This underlying lattice provides a fixed coordinate system where dimensionality acquires explicit physical meaning (e.g., molecular counts or active servers). Our architecture leverages this exact geometric structure to apply spatial visualization techniques.

\paragraph{Existing PMC Visualizations}
Although PMC-tailored visualization support remains limited, current tools (such as PMC-VIS~\cite{Korn2023PMCVIS} and MDPVis~\cite{McGregor2015}) predominantly focus on discrete-time, non-deterministic models that fail to capture the temporal dynamics aspect inherent to CTMCs. In contrast, the few tools that support CTMCs typically focus on isolated execution paths (such as \emph{TraceVis} ~\cite{Gros2021TraceVis} for counterexample debugging) or rely on basic node-link diagrams, such as the programmatic visualization library \texttt{Stormvogel}. These traditional graph representations are fundamentally static, lack meaningful interactivity, and suffer from severe scalability limitations, quickly degrading into tangled layouts where excessive overlapping lines make the model impossible to read when applied to realistic models. Consequently, there is a critical need for a scalable, interactive visualization framework that allows domain experts to intuitively explore the structural nature and underlying temporal dynamics of CTMCs.

\paragraph{Visualizing Multivariate States}

To mitigate the severe scalability limits of traditional node-link diagrams \cite{Elmqvist2008}, visualizing massive, high-dimensional Markov chains requires integrating spatial and multivariate analytical techniques. To derive semantically meaningful coordinates from high-dimensional state vectors, our framework incorporate nonlinear \emph{Dimensionality Reduction} (DR), specifically t-SNE \cite{Vandermaaten08a} and UMAP \cite{McInnes2018}, which are established standards for preserving local neighborhood structures \cite{Cashman2025}. To further resolve the overlapping transitions that plague dense 2D planar views, we also support 3D embeddings, which have been shown to effectively untangle complex topologies \cite{Ware2008}. Because these geometric projections abstract away exact state variable valuations, we pair them with \emph{Parallel Coordinates Plots} (PCPs) \cite{Nobre2019}. PCPs allow users to interactively ``brush'' across parallel axes to filter specific variables, directly linking quantitative criteria to the spatial embedding \cite{Korn2023PMCVIS}.

\paragraph{Visually Guided Abstraction Refinement}

Because probabilistic counterexample generation for transient CTMC analysis remains unavailable \cite{Han_Providing_2007}, analysts mitigating state-space explosion rely on abstraction techniques such as probabilistic lumping and CEGAR \cite{Clarke2000,Nguyen}. For genetic circuits, stochastic model checking translates regulatory networks into CTMCs and checks CSL properties numerically \cite{Madsen2014}, with population models typically reduced by aggregating neighboring molecular-count states on the integer lattice. The abstractions in our \textit{Genetic Toggle Switch} \cite{Madsen2014} case study are \emph{spatial coarse-grainings} of a birth--death CTMC \cite{Katsoulakis2003}, conceptually analogous to Gillespie's $\tau$-leaping \cite{Gillespie2001}, but coarsening state space rather than time. The construction preserves expected drift but inflates local jump variance (Appendix~\ref{appendix:abstraction}), so it is approximate rather than a sound bisimulation. When such grids fail (probability mass appears artificially ``stuck''), the cause may be this variance inflation rather than genuine dynamics, yet numerical outputs alone cannot tell the two apart. CEGAR-style algorithms further tend to prioritize localized logical failures over the global temporal flow of probability mass, while manual grid design remains trial-and-error. Our framework instead serves as a visual diagnostic environment for this refinement process, animating transient probability flux across topological embeddings to reveal where grids need finer resolution and where coarser resolution may suffice.

\section{Visualization Design \& Architecture }

Our visual analytics framework bridges the gap between formal verification engines and interactive exploration. The architecture consists of an automated backend data processing pipeline to extract and embed structural model data and a frontend dashboard built for time-synchronized multivariate analysis.

\subsection{Data Processing Pipeline}

\begin{figure}
  \includegraphics[width=1\linewidth]{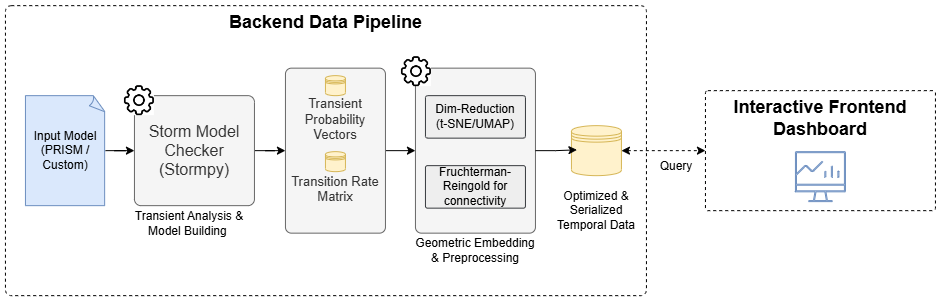}
  \caption{The data processing pipeline: transforming formal models into visualizable artifacts. Raw transient probability distributions and transition rates are computed via \texttt{Stormpy}, dimensionality-reduced, and serialized into \texttt{Parquet} format for visualization.}
  \label{fig:pipeline}
\end{figure}

To power our visualization, we extract transient distributions, transition matrices, and state variables via an automated \texttt{stormpy} pipeline (Fig.~\ref{fig:pipeline}). \textbf{(1) Data Extraction} utilize the \texttt{stormpy} Python API to programmatically build sparse CTMC models from standard \textsc{Prism} (or custom JSON) formats. By directly interfacing with Storm's transient analysis engines, the pipeline computes probability vectors for every reachable state across a defined temporal grid, while simultaneously exporting the transition rate matrix and the explicit high-dimensional variable valuations for each state ID. \textbf{(2) Geometric Embedding} computes 2D and 3D spatial coordinates by applying DR (t-SNE or UMAP) directly to the $d$-dimensional state vectors ($\mathbf{x}_s \in \mathbb{N}^d$) mapping similar states are positioned adjacently in the visual manifold. To prevent disconnected visual artifacts in heavily abstracted models, it also supports force-directed layouts (Fruchterman--Reingold \cite{Hamaguchi2024}) to preserve structural topological connectivity. \textbf{(3) Serialization} merges these coordinate embeddings, state variables, and time-series probability tables into a highly compressed, columnar \texttt{Apache Parquet} format to guarantee low-latency interactions in the web frontend.

\subsection{Front-end and Feature Design}

\begin{figure}[t]
  \centering
  \includegraphics[width=\textwidth]{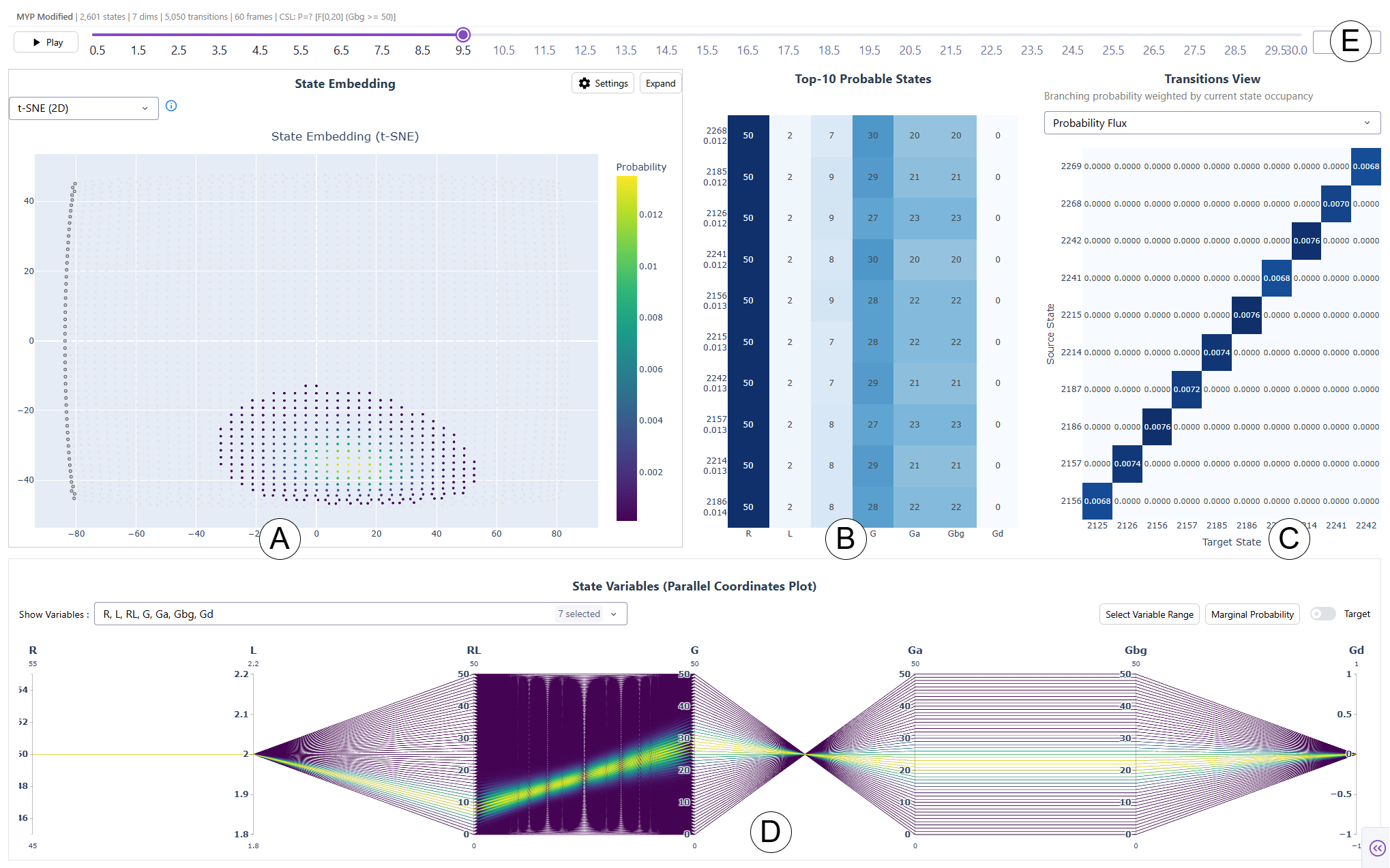}
   \caption{Overview of the visualization dashboard. (A) State Embedding View showing global topology; (B) Top-10 Probable States table and (C) Transitions View matrix, acting as on-demand panels highlighting dominant metrics during spatial zooming; and (D) Parallel Coordinates Plot for multivariate filtering. A global temporal controller (E) synchronizes all views.}
  \label{fig:dashboard}
\end{figure}

\label{subsec:structural_exploration_state_pace}

\paragraph{State Embedding View (Network Graph)}: This central view (Fig.~\ref{fig:dashboard}-A) helps users navigate the state space by rendering each state as a node at its precomputed 2D or 3D coordinates. With t-SNE or UMAP layouts, which preserve local neighborhoods, nearby nodes usually represent states with similar variable values (e.g., similar molecule counts). Alternatively, to support targeted multivariate exploration, user can bypass algorithmic projections and directly assign individual state variables to the spatial axes. This avoids the scalability gap present in traditional static node-link diagrams, such as those in \texttt{Stormvogel}, which degrade into visual clutter for large state spaces. For heavily abstracted models lacking sufficient variable variance, standard force-directed layouts are applied as a fallback to maintain basic visual connectivity. Node colors dynamically map to system properties, encoding transient probabilities (via linear or logarithmic scales to expose rare states) or specific state variables to isolate high-probability attractors.

\paragraph{Localized Contextual Inspection} To mitigate visual clutter in dense network graph, transition edges are hidden by default. When users zoom or spatially select a subset of nodes within the embedding view, a suite of assistive panels dynamically updates to reflect only that local neighborhood. This includes a \textit{Top-10 Probable States} table (Fig.~\ref{fig:dashboard}-B) detailing state variable counts for the most significant local states, and a \textit{Transitions View} (Fig.~\ref{fig:dashboard}-C). The latter provides localized metrics such as top-$k$ outgoing paths and probability flux heatmaps, which weight edges by current state occupancy to reveal the system's active transition ``highways''.

\paragraph{Multivariate Analysis (PCP)} While topological embeddings provide a global overview, they abstract away the precise state valuations needed for verification. The PCP (Fig.~\ref{fig:dashboard}-D) maps each state variable to vertical axes allowing users to interactively ``brush'' quantitative thresholds (e.g., $10 \le \textit{Species A} \le 50$). This action bidirectionally linked to the \textit{State Embedding View}, immediately highlighting the corresponding state subset within the global topology.

\paragraph{Temporal Reasoning and Dynamics} Because CTMCs evolve stochastically, a global time controller (Fig.~\ref{fig:dashboard}-E) synchronizes the entire dashboard. As users adjust the simulation time, the geometric layout remains fixed to preserve the mental map, while node color intensities, PCP distributions, and auxiliary panels update simultaneously to reflect the shifting transient probability mass. For subsets isolated via the PCP or network graph, the framework provides two on-demand statistical views: a \textit{Marginal Probability} modal showing the probability distribution of a selected variable at the given timestep, and a \textit{Probability Flow} view plotting the aggregated transient probability of the subset states across all simulated frames.

\paragraph{Settings and Configuration}
\label{subsec:settings}
To support comparative analysis, users can switch between models (datasets) or utilize a multi-tab workspace to compare different models or varying levels of abstraction side-by-side. To accommodate different analytical needs, the framework includes a runtime configuration panel that allows users to change visual encodings without reloading the application.     The panel provides granular control over visual parameters such as to adjust node size, change visual mapping of embedding view allowing users to color nodes by linear probability, logarithmic probability, or specific state variables to inspect structural gradients. To manage visual clutter in dense models, a configurable \textit{Minimum Probability Threshold} isolates the active probability mass by visually muting states below a defined occupancy probability, preserving the global structural context. Finally, a Target States input supports ad-hoc hypothesis testing, allowing users to highlight satisfying state subsets using simplified logical expressions (e.g., \texttt{Gbg >= 50}).

\subsection{Implementation Architecture} 
The framework is structured as a decoupled web application, separating computationally intensive verification tasks from the interactive visualization layer to ensure scalability and cross-platform accessibility. The automated backend pipeline utilizes Python and \texttt{stormpy} for CTMC exploration. To manage memory overhead, static state valuations and topological embeddings are decoupled from dynamic probability distributions and serialized into columnar \texttt{Apache Parquet} tables, while transitions are organized as sparse, reaction-indexed edge-lists. Built with \textit{Plotly Dash}~\cite{plotly_dash} and \textit{React.js}~\cite{react_js}, the frontend leverages \textit{WebGL}~\cite{webgl} acceleration to dynamically join temporal probability slices with precomputed coordinates and render transition geometries directly via GPU buffers, avoiding standard SVG rendering bottlenecks.

\section{Evaluation and User Scenarios}

To demonstrate the framework's analytical capabilities, we evaluate two models from standard PMC benchmark suites. The first is the \textit{Genetic Toggle Switch} \cite{gardner2000construction,Madsen2014,Hahn2019QComp}, featuring two competing repressor proteins (\textit{LacI} and \textit{TetR}). We selected this compact, 2D model because its clear grid topology establishes an intuitive baseline for demonstrating and validating the visually guided abstraction-refinement workflow. The objective is to evaluate the reachability property defined by the query 
 $P_{=?} [\Diamond^{[0,180]} ((\textit{LacI} < 50) \land (\textit{TetR} > 40))]$.
In plain terms, this query computes the probability that the system eventually reaches a target state where \textit{LacI} is less than 50 and \textit{TetR} exceeds 40 within 180 seconds. To ensure transient behaviors are visually salient, we modified the \textit{IPTG} constant to 100, shifting the original rare-event dynamics ($10^{-13}$) into a more interpretable probability range. We restored the concrete model  and compared it against several manually generated abstraction variations. The second model, chosen purely for its high-dimensional complexity, is the \textit{8-station Cyclic Server Polling System} (\texttt{poll8.sm}) \cite{PRISM-Polling}. This model generate a 10-dimensional state space tracking server states and eight independent stations.

\subsection{Exploring Model Dynamics}
\label{subsec:use_scenario_1}

While PMC engines can efficiently compute the numerical result of a reachability property, they hide the underlying spatiotemporal pathways. To explore the transient model dynamics driving this property, an analyst can use the visual dashboard to first define the target condition in the CSL property, which immediately highlights the satisfying nodes within the primary embedding-network graph (projected directly from the [LacI, TetR] state vectors). Although the 2-dimensional nature of the Genetic Toggle Switch permits direct spatial mapping, we process it through the framework's dimensionality reduction pipeline to demonstrate the generalized visual workflow that is often applied to higher-dimensional systems. (An additional step-by-step visual breakdown of this exploratory process is detailed in Appendix~\ref{appendix:exploration}).

By initiating the temporal animation\footnote{\label{fn:videodemo}Video demonstration available at: \url{https://doi.org/10.5281/zenodo.22850292}}, the analyst can visually track how the transient probability mass flows through the state space. To isolate the most dominant trajectories and reduce visual noise, the analyst can set a minimum probability threshold of $0.001$. As the timeline approaches timestep 144 (seconds), this filtering reveals a concentrated probability cluster actively intersecting the target states. The analyst can rapidly cross-verify the specific molecular counts of this cluster (e.g., \textit{LacI} near 36, \textit{TetR} near 48) using interactive tooltips and the synchronized local heatmap.

For deeper structural inspection, an analyst can leverage the bi-directionally linked PCP. Brushing specific ranges on the \textit{LacI} and \textit{TetR} axes instantly isolates the corresponding states across all views. To evaluate this subset's temporal behavior, the on-demand \textit{Probability Flow} chart reveals a distinct surge in aggregated probability mass after timestep 100 (seconds). Zooming into a specific topological cluster then dynamically resolves finer structural details: directed edges emerge, explicitly annotated with driving actions like \textit{R\_LacI\_Dynamics} and \textit{R\_TetR\_Dynamics}. Concurrently, the \textit{Transitions View} dynamically refreshes its mini-plots including probability flux matrix to display only the localized transitions occurring within this selection, while the \textit{Marginal Probability} histogram confirms the overall variable distribution. Through this integrated workflow, the framework transforms complex stochastic data into an interpretable visual environment.

\subsection{Guiding Abstraction Refinement}
\label{subsec:use_scenario_2}

We next show how the framework supports a human-in-the-loop
abstraction-refinement workflow on the genetic toggle switch.
Appendix~\ref{appendix:abstraction} gives the full construction; here, we
focus on how visual analysis drives each refinement decision.

\begin{figure}
    \centering
    \includegraphics[width=0.95\linewidth]{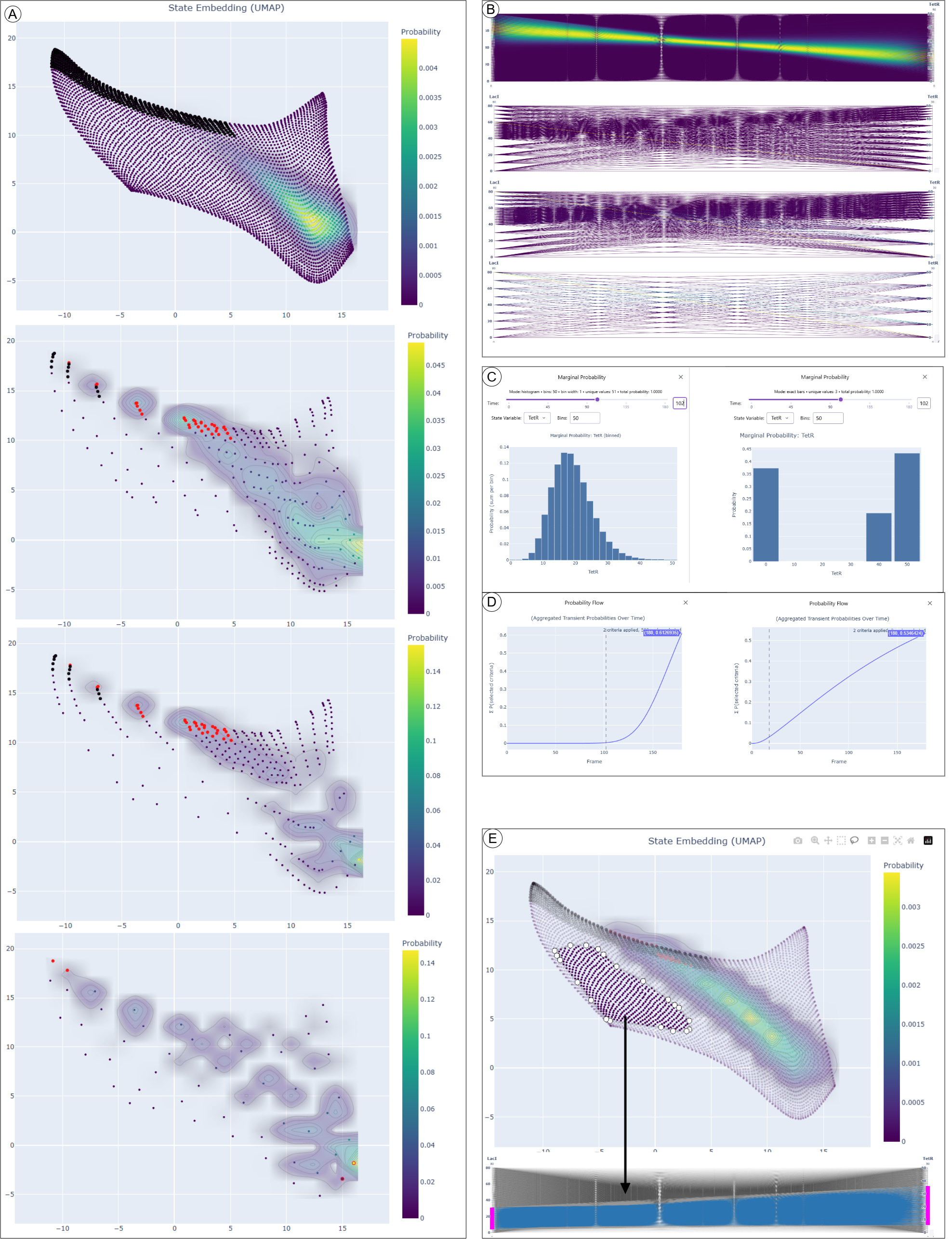}
    \caption{Visually guided abstraction refinement of the
    \textit{Genetic Toggle Switch}.
    \textbf{(A)} State-space embeddings progressing from the coarsest abstraction L0 (bottom) through L1 and L2, and the concrete model (top).
    \textbf{(B)} Stacked PCPs expose the loss and recovery of intermediate
    molecular-count states under different grid resolutions.
    \textbf{(C)} Marginal distributions reveal coarse discretization of the
    transient dynamics.
    \textbf{(D)} Probability-flow views expose temporal discrepancies in
    selected regions.
    \textbf{(E)} Bi-directional linking maps a visually identified
    probability corridor back to explicit \textit{LacI} and \textit{TetR}
    ranges, yielding candidate regions for refinement.}
    \label{fig:usecase2}
\end{figure}

We start from a deliberately coarse abstraction, L0 (step size 10 on both
species), which reduces the 4,131-state CTMC to 54 states but shifts the
property value from $0.6299$ to $0.5081$. The scalar result signals that
L0 is inaccurate, but not where or why. Loading L0 beside the concrete
chain in the multi-tab workspace and playing the temporal
animation\footref{fn:videodemo} reveals two problems.

First, probability mass is artificially concentrated in the
high-\textit{LacI} region: at $t=180\,\mathrm{s}$, the concrete chain keeps
less than $1.3\%$ of its mass in $\mathit{LacI}\in[60,80]$, whereas L0
keeps $19\%$ (Fig.~\ref{fig:usecase2}-C,D). This is a consequence of the
coarse graining, which preserves the local mean drift but replaces frequent
small jumps with fewer, larger ones.
Second, the neighborhoods around the
property boundary are represented too coarsely:
$\mathit{LacI}=50$ fails the target while $\mathit{LacI}=40$ satisfies it,
so entering the target region becomes a large discrete jump rather than a
gradual movement of probability mass across the threshold.
These two observations directly determine the first refinement. We refine
the boundary regions $\mathit{LacI}\in[40,60]$ and
$\mathit{TetR}\in[30,50]$ to step 2, and the high-\textit{LacI} region
$\mathit{LacI}\in[60,80]$ more moderately to step 5. The resulting model,
L1, has 266 states and a property value of $0.5726$, cutting the error of
L0 by $53\%$.
Stepping through L1 across successive frames then exposes a second pattern:
in the concrete chain, probability follows a diagonal corridor from roughly
$(\mathit{LacI},\mathit{TetR})\approx(80,5)$ to $(45,35)$, and L1 misses
its early portion because $\mathit{TetR}=5$ is absent from its grid
(Fig.~\ref{fig:usecase2}-A). Brushing the corridor in the embedding
immediately recovers its corresponding \textit{LacI} and \textit{TetR} ranges
(Fig.~\ref{fig:usecase2}-E). We therefore place a step of 5 over
$\mathit{TetR}\in[0,40]$ and recover the added grid budget by coarsening
less critical points approaching the threshold, while retaining fine
resolution across the threshold itself.

The resulting model, L2, still has exactly 266 states, but its property
value rises to $0.6242$, only $0.006$ below the concrete value, reducing
the error by approximately $90\%$ relative to L1 and by $95\%$ relative
to L0. The L1--L2 comparison isolates the value of visual guidance: both
models have the same number of states, yet reallocating the same budget
according to the observed probability-flow structure yields a substantially
more accurate abstraction. Neither the scalar property value nor the CSL
query alone indicates where resolution should be spent.

The concrete chain is used here as a controlled reference to validate that
the visually highlighted regions correspond to genuine abstraction errors;
it is not a requirement of the intended workflow. For larger CTMCs, the
workflow instead begins from a tractable abstraction and uses the same visual
analysis to identify where transient mass accumulates, which boundaries are
too coarse, and which regions carry the dominant probability flow. Without
a concrete reference, this guidance is diagnostic rather than a formal
certificate of accuracy; extending the refinement workflow to substantially
larger state spaces remains future work.

\subsection{High Dimensionality Exploration}
\label{subsec:use_scenario_3}
To evaluate the framework's scalability and its capacity to visualize complex multivariate systems, we utilize the \textit{8-station Cyclic Server Polling System}. This model generates a 10-dimensional state space comprising the server location ($s$), server action ($a$), and the status of eight independent stations ($s_1 \dots s_8$). While standard benchmark queries typically evaluate the cyclic return time to the origin station, we deliberately adapted the CSL property to measure the transient reachability of an intermediate node: $P_{=?} [\Diamond^{\le 0.05} (s=4 \land a=0)]$
(calculates the probability that the server reaches station 4 and enters an idle state within 0.05 time units) This targeted modification prevents visual overlap, providing a clear demonstration on how probability mass flows through a 10-dimensional space. 

\begin{figure}[htpb]
    \centering
    \includegraphics[width=0.9\linewidth]{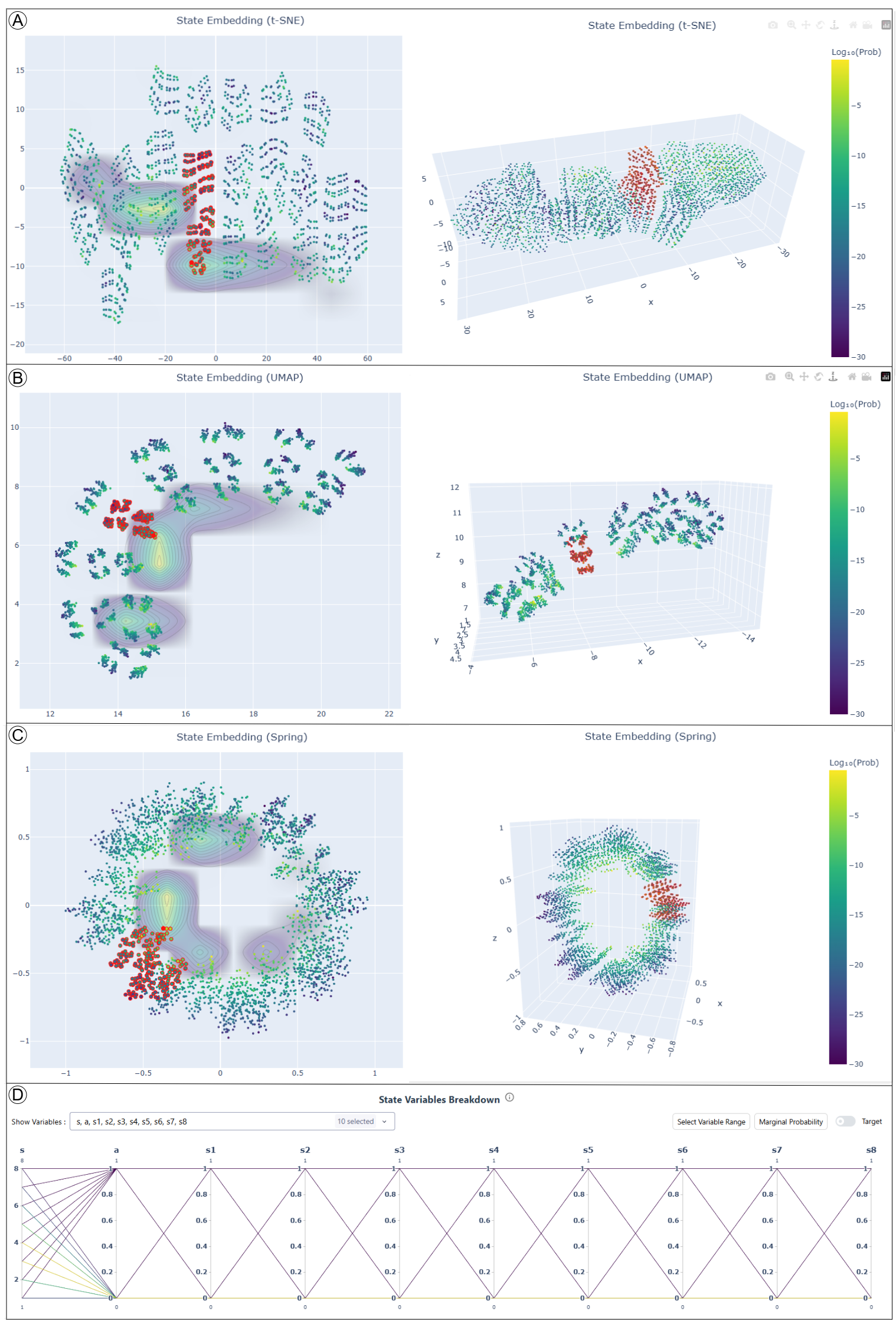}
    \caption{Topological projections of the 10-dimensional Cyclic Polling System. \textbf{(A, B)} t-SNE and UMAP embeddings isolate local state-variable clusters, prioritizing the binary configurations of the eight stations. \textbf{(C)} The Spring (force-directed) layout captures the macroscopic transition structure, revealing the continuous cyclic nature of the polling server. \textbf{(D)} The 10-axis PCP enables precise, high-dimensional filtering across all server and station variables.}
    \label{fig:usecase3}
\end{figure}

When exploring such high-dimensional spaces, a single dimensionality reduction technique might fail to capture all structural dynamics. As illustrated in Fig.~\ref{fig:usecase3}, projecting the 10-dimensional polling system provides vastly different insights depending on the method. Notably, the force-directed Spring layout (Fig.~\ref{fig:usecase3}-C) successfully reconstructs the macroscopic cyclic behavior of the system, forming a continuous topological ring that reflects the server polling stations 1 through 8. In contrast, t-SNE and UMAP (Fig.~\ref{fig:usecase3}-A, B) prioritize local neighborhoods, breaking the macroscopic ring to cluster states based on the binary statuses of individual stations. To ensure that transient low-probability states remain more visible across topologies, node colors are mapped using a logarithmic scale ($\log_{10}$). Finally, while these spatial projections provide a high-level overview, the synchronized 10-axis PCP (Fig.~\ref{fig:usecase3}-D) remains essential for exact multivariate filtering, allowing the users to isolate specific configurations in the spatial embeddings.

\section{Discussion}

As demonstrated across our evaluations, this interactive approach provides
structural and temporal insights that traditional scalar outputs cannot
capture. In exploratory workflows
(Sect.~\ref{subsec:use_scenario_1}), visualizing the evolution of transient
probability mass over time reveals how the CTMC moves through the state space,
allowing analysts to identify active probability corridors and the temporal
patterns that lead to property satisfaction. For abstraction refinement
(Sect.~\ref{subsec:use_scenario_2}), the same dynamic view exposes where an
abstract model distorts the underlying probability flow and helps identify
where additional resolution is needed. In the \textit{Genetic Toggle Switch},
this visual guidance reduced the abstraction error by 95\% through two targeted
refinement steps. Finally, the 10-dimensional Cyclic Server Polling System
(Sect.~\ref{subsec:use_scenario_3}) demonstrates how coordinated embeddings
and multivariate views can make otherwise difficult-to-interpret
high-dimensional CTMC dynamics accessible. Overall, visualizing probability
mass as it evolves over time transforms PMC results from static numerical
outputs into an interpretable visualization of the system's stochastic dynamics.

\section{Conclusion}
The proposed visual analytics framework bridges the gap between the mathematical rigor of probabilistic model checking and the need for interpretable model exploration through visualization. By translating dense numerical outputs of PMC engines into clear spatial and temporal patterns, our framework empowers domain specialists to conduct visual model exploration and assist in abstraction refinement, while also providing a valuable educational platform for learners to intuitively grasp complex stochastic dynamics.

Because CTMC behaviors unfold continuously over real time, their transient dynamics are inherently more challenging to visualize than discrete-time models. By directly tackling this complexity, our framework provides a much-needed visual complement to standard numerical verification. While fundamental computational constraints dictate that massive models must first be abstracted into finite representations, our tool is explicitly designed to guide and validate that essential refinement process. To transition into a comprehensive analytical pipeline, future development will prioritize architectural optimizations to expand visual scalability and the design of a specialized API for direct integration with prominent PMC engines, enabling efficient streaming of dynamic verification data.

%
%
%
\clearpage
\bibliographystyle{splncs04}
\bibliography{references}

@String{Computing = "Computing" }

@String{Computer = "{IEEE} Computer" }

@String{Springer = "Springer-Verlag" }

@book{baier2008principles,
  title={Principles of Model Checking},
  author={Baier, Christel and Katoen, Joost-Pieter},
  year={2008},
  publisher={MIT Press}
}

@inbook{Kwiatkowska2007,
  author    = {Kwiatkowska, Marta and Norman, Gethin and Parker, David},
  title     = {Stochastic Model Checking},
  year      = {2007},
  publisher = {Springer Berlin Heidelberg},
  address   = {Berlin, Heidelberg},
  pages     = {220--270},
  isbn      = {978-3-540-72522-0},
  doi       = {10.1007/978-3-540-72522-0_6},
  url       = {https://doi.org/10.1007/978-3-540-72522-0_6}
}

@inbook{Kwiatkowska2002prism,
  title = {PRISM: Probabilistic Symbolic Model Checker},
  ISBN = {9783540460299},
  ISSN = {0302-9743},
  url = {http://dx.doi.org/10.1007/3-540-46029-2_13},
  DOI = {10.1007/3-540-46029-2_13},
  booktitle = {Computer Performance Evaluation: Modelling Techniques and Tools},
  publisher = {Springer Berlin Heidelberg},
  author = {Kwiatkowska,  Marta and Norman,  Gethin and Parker,  David},
  year = {2002},
  pages = {200–204}
}

@inproceedings{dehnert2017storm,
  doi = {10.48550/ARXIV.1702.04311},
  url = {https://arxiv.org/abs/1702.04311},
  author = {Dehnert,  Christian and Junges,  Sebastian and Katoen,  Joost-Pieter and Volk,  Matthias},
  booktitle = {Proceedings of the 29th International Conference on Computer Aided Verification (CAV'17)},
  title = {A storm is Coming: A Modern Probabilistic Model Checker},
  publisher = {arXiv},
  year = {2017},
  copyright = {arXiv.org perpetual,  non-exclusive license}
}

@article{Baier2003,
  title = {Model-checking algorithms for continuous-time markov chains},
  volume = {29},
  ISSN = {0098-5589},
  url = {http://dx.doi.org/10.1109/TSE.2003.1205180},
  DOI = {10.1109/tse.2003.1205180},
  number = {6},
  journal = {IEEE Transactions on Software Engineering},
  publisher = {Institute of Electrical and Electronics Engineers (IEEE)},
  author = {Baier,  C. and Haverkort,  B. and Hermanns,  H. and Katoen,  J.-P.},
  year = {2003},
  month = jun,
  pages = {524–541}
}

@INCOLLECTION{Korn2023PMCVIS,
  title     = "{PMC-VIS}: An interactive visualization tool for Probabilistic
               Model Checking",
  booktitle = "Software Engineering and Formal Methods",
  author    = "Korn, Max and M{\'e}ndez, Juli{\'a}n and Kl{\"u}ppelholz, Sascha
               and Langner, Ricardo and Baier, Christel and Dachselt, Raimund",
  publisher = "Springer Nature Switzerland",
  pages     = "361--375",
  series    = "Lecture Notes in Computer Science",
  year      =  2023,
  address   = "Cham",
  copyright = "https://creativecommons.org/licenses/by/4.0",
  doi = "https://doi.org/10.1007/978-3-031-47115-5_20"
}

@INPROCEEDINGS{McGregor2015,
  author={McGregor, Sean and Buckingham, Hailey and Dietterich, Thomas G. and Houtman, Rachel and Montgomery, Claire and Metoyer, Ronald},
  booktitle={2015 IEEE Symposium on Visual Languages and Human-Centric Computing (VL/HCC)}, 
  title={Facilitating testing and debugging of Markov Decision Processes with interactive visualization}, 
  year={2015},
  pages={53-61},
  doi={10.1109/VLHCC.2015.7357198}
}

@INCOLLECTION{Gros2021TraceVis,
  title     = "{TraceVis}: Towards visualization for deep statistical model
               checking",
  booktitle = "Leveraging Applications of Formal Methods, Verification and
               Validation: Tools and Trends",
  author    = "Gros, Timo P and Gro{\ss}, David and Gumhold, Stefan and
               Hoffmann, J{\"o}rg and Klauck, Michaela and Steinmetz, Marcel",
  publisher = "Springer International Publishing",
  pages     = "27--46",
  series    = "Lecture Notes in Computer Science",
  year      =  2021,
  address   = "Cham",
  doi="https://doi.org/10.1007/978-3-030-83723-5_3"
}

@misc{Cashman2025,
  doi = {10.48550/ARXIV.2503.08836},
  url = {https://arxiv.org/abs/2503.08836},
  author = {Cashman,  Dylan and Keller,  Mark and Jeon,  Hyeon and Kwon,  Bum Chul and Wang,  Qianwen},
  title = {A Critical Analysis of the Usage of Dimensionality Reduction in Four Domains},
  publisher = {arXiv},
  year = {2025},
  copyright = {Creative Commons Attribution 4.0 International}
}

@article{Vandermaaten08a,
  author  = {Laurens van der Maaten and Geoffrey Hinton},
  title   = {Visualizing Data using t-SNE},
  journal = {Journal of Machine Learning Research},
  year    = {2008},
  volume  = {9},
  number  = {86},
  pages   = {2579--2605},
  url     = {http://jmlr.org/papers/v9/vandermaaten08a.html}
}

@misc{McInnes2018,
  doi = {10.48550/ARXIV.1802.03426},
  url = {https://arxiv.org/abs/1802.03426},
  author = {McInnes,  Leland and Healy,  John and Melville,  James},
  title = {UMAP: Uniform Manifold Approximation and Projection for Dimension Reduction},
  publisher = {arXiv},
  year = {2018},
  copyright = {arXiv.org perpetual,  non-exclusive license}
}

@article{Nobre2019,
  title = {The State of the Art in Visualizing Multivariate Networks},
  volume = {38},
  ISSN = {1467-8659},
  url = {http://dx.doi.org/10.1111/cgf.13728},
  DOI = {10.1111/cgf.13728},
  number = {3},
  journal = {Computer Graphics Forum},
  publisher = {Wiley},
  author = {Nobre,  C. and Meyer,  M. and Streit,  M. and Lex,  A.},
  year = {2019},
  month = jun,
  pages = {807–832}
}

@inproceedings{Elmqvist2008,
  title = {ZAME: Interactive Large-Scale Graph Visualization},
  url = {http://dx.doi.org/10.1109/PACIFICVIS.2008.4475479},
  DOI = {10.1109/pacificvis.2008.4475479},
  booktitle = {2008 IEEE Pacific Visualization Symposium},
  publisher = {IEEE},
  author = {Elmqvist,  Niklas and Do,  Thanh-Nghi and Goodell,  Howard and Henry,  Nathalie and Fekete,  Jean-Daniel},
  year = {2008},
  month = mar,
  pages = {215–222}
}

@article{Ware2008,
  title = {Visualizing graphs in three dimensions},
  volume = {5},
  ISSN = {1544-3965},
  url = {http://dx.doi.org/10.1145/1279640.1279642},
  DOI = {10.1145/1279640.1279642},
  number = {1},
  journal = {ACM Transactions on Applied Perception},
  publisher = {Association for Computing Machinery (ACM)},
  author = {Ware,  Colin and Mitchell,  Peter},
  year = {2008},
  month = jan,
  pages = {1–15}
}

@misc{Hamaguchi2024,
  doi = {10.48550/ARXIV.2412.20317},
  url = {https://arxiv.org/abs/2412.20317},
  author = {Hamaguchi,  Hiroki and Marumo,  Naoki and Takeda,  Akiko},
  title = {Initial Placement for Fruchterman--Reingold Force Model With Coordinate Newton Direction},
  publisher = {arXiv},
  year = {2024},
  copyright = {arXiv.org perpetual,  non-exclusive license}
}

@article{Madsen2014,
  title = {Stochastic Model Checking of Genetic Circuits},
  volume = {11},
  ISSN = {1550-4840},
  url = {http://dx.doi.org/10.1145/2644817},
  DOI = {10.1145/2644817},
  number = {3},
  journal = {ACM Journal on Emerging Technologies in Computing Systems},
  publisher = {Association for Computing Machinery (ACM)},
  author = {Madsen,  Curtis and Zhang,  Zhen and Roehner,  Nicholas and Winstead,  Chris and Myers,  Chris},
  year = {2014},
  month = dec,
  pages = {1–21}
}

@misc{PRISM-Polling,
  author       = {{PRISM Benchmark Suite}},
  title        = {Case Studies: Polling System},
  howpublished = {\url{https://www.prismmodelchecker.org/casestudies/polling.php}},
  note         = {Accessed: 2026-03-28}
}

@misc{plotly_dash,
  author       = {{Plotly Technologies Inc.}},
  title        = {Dash: Analytical Web Apps for Python},
  year         = {2024},
  url          = {https://dash.plotly.com/},
  note         = {Accessed: 2024-04-14}
}

@misc{react_js,
  author       = {{Meta Platforms, Inc.}},
  title        = {React: The library for web and native user interfaces},
  year         = {2024},
  url          = {https://react.dev/},
  note         = {Accessed: 2024-04-14}
}

@misc{webgl,
  author       = {{Khronos Group}},
  title        = {{WebGL}: Web Graphics Library},
  year         = {2024},
  url          = {https://get.webgl.org/},
  note         = {Accessed: 2024-04-14}
}

@inbook{Kwiatkowska2011,
  title = {PRISM 4.0: Verification of Probabilistic Real-Time Systems},
  ISBN = {9783642221101},
  ISSN = {1611-3349},
  url = {http://dx.doi.org/10.1007/978-3-642-22110-1_47},
  DOI = {10.1007/978-3-642-22110-1_47},
  booktitle = {Computer Aided Verification},
  publisher = {Springer Berlin Heidelberg},
  author = {Kwiatkowska,  Marta and Norman,  Gethin and Parker,  David},
  year = {2011},
  pages = {585–591}
}

@inbook{Anderson2011,
  title = {Continuous Time Markov Chain Models for Chemical Reaction Networks},
  ISBN = {9781441967664},
  url = {http://dx.doi.org/10.1007/978-1-4419-6766-4_1},
  DOI = {10.1007/978-1-4419-6766-4_1},
  booktitle = {Design and Analysis of Biomolecular Circuits},
  publisher = {Springer New York},
  author = {Anderson,  David F. and Kurtz,  Thomas G.},
  year = {2011},
  pages = {3–42}
}

@article{Michaelides2019,
  title = {Geometric fluid approximation for general continuous-time Markov chains},
  volume = {475},
  ISSN = {1471-2946},
  url = {http://dx.doi.org/10.1098/rspa.2019.0100},
  DOI = {10.1098/rspa.2019.0100},
  number = {2229},
  journal = {Proceedings of the Royal Society A: Mathematical,  Physical and Engineering Sciences},
  publisher = {The Royal Society},
  author = {Michaelides,  Michalis and Hillston,  Jane and Sanguinetti,  Guido},
  year = {2019},
  pages = {20190100}
}

@article{marsan1995modelling,
  title = {Modelling with Generalized Stochastic Petri Nets},
  volume = {26},
  ISSN = {0163-5999},
  url = {http://dx.doi.org/10.1145/288197.581193},
  DOI = {10.1145/288197.581193},
  number = {2},
  journal = {ACM SIGMETRICS Performance Evaluation Review},
  publisher = {Association for Computing Machinery (ACM)},
  author = {Marsan,  M. Ajmone and Balbo,  G. and Conte,  G. and Donatelli,  S. and Franceschinis,  G.},
  year = {1998},
  month = Aug,
  pages = {2}
}

@inbook{Clarke2000,
  title = {Counterexample-Guided Abstraction Refinement},
  ISBN = {9783540450474},
  ISSN = {1611-3349},
  url = {http://dx.doi.org/10.1007/10722167_15},
  DOI = {10.1007/10722167_15},
  booktitle = {Computer Aided Verification},
  publisher = {Springer Berlin Heidelberg},
  author = {Clarke,  Edmund and Grumberg,  Orna and Jha,  Somesh and Lu,  Yuan and Veith,  Helmut},
  year = {2000},
  pages = {154–169}
}

@inbook{Nguyen,
  title = {Enhancing Program Verification with Lemmas},
  ISBN = {9783540705451},
  ISSN = {1611-3349},
  url = {http://dx.doi.org/10.1007/978-3-540-70545-1_34},
  DOI = {10.1007/978-3-540-70545-1_34},
  booktitle = {Computer Aided Verification},
  publisher = {Springer Berlin Heidelberg},
  author = {Nguyen,  Huu Hai and Chin,  Wei-Ngan},
  pages = {355–369},
  year = {2008}
}

@article{Katsoulakis2003,
  author  = {Katsoulakis, Markos A. and Majda, Andrew J. and Vlachos, Dionisios G.},
  title   = {Coarse-grained stochastic processes for microscopic lattice systems},
  journal = {Proceedings of the National Academy of Sciences},
  volume  = {100},
  number  = {3},
  pages   = {782--787},
  year    = {2003},
  doi     = {10.1073/pnas.242741499}
}

@article{Gillespie2001,
  author  = {Gillespie, Daniel T.},
  title   = {Approximate accelerated stochastic simulation of chemically reacting systems},
  journal = {The Journal of Chemical Physics},
  volume  = {115},
  number  = {4},
  pages   = {1716--1733},
  year    = {2001},
  doi     = {10.1063/1.1378322}
}

@incollection{Han_Providing_2007,
  title = {Providing Evidence of Likely Being on Time: Counterexample Generation for {{CTMC}} Model Checking},
  shorttitle = {Providing Evidence of Likely Being on Time},
  booktitle = {Automated Technology for Verification and Analysis},
  author = {Han, Tingting and Katoen, Joost-Pieter},
  editor = {Namjoshi, Kedar S. and Yoneda, Tomohiro and Higashino, Teruo and Okamura, Yoshio},
  year = 2007,
  volume = {4762},
  pages = {331--346},
  publisher = {Springer Berlin Heidelberg},
  address = {Berlin, Heidelberg},
  doi = {10.1007/978-3-540-75596-8_24},
  url = {http://link.springer.com/10.1007/978-3-540-75596-8_24},
  urldate = {2026-09-22},
  isbn = {978-3-540-75595-1},
  langid = {english}
}

@article{gardner2000construction,
  title={Construction of a genetic toggle switch in Escherichia coli},
  author={Gardner, Timothy S and Cantor, Charles R and Collins, James J},
  journal={Nature},
  volume={403},
  number={6767},
  pages={339--342},
  year={2000},
  publisher={Nature Publishing Group UK London}
}

@inproceedings{Hahn2019QComp,
  author    = {Ernst Moritz Hahn and
               Arnd Hartmanns and
               Christian Hensel and
               Michaela Klauck and
               Joachim Klein and
               Jan K{\v{r}}et{\'{\i}}nsk{\'y} and
               David Parker and
               Tim Quatmann and
               Enno Ruijters and
               Marcel Steinmetz},
  title     = {The 2019 Comparison of Tools for the Analysis of Quantitative Formal Models},
  booktitle = {Tools and Algorithms for the Construction and Analysis of Systems},
  series    = {Lecture Notes in Computer Science},
  volume    = {11429},
  pages     = {69--92},
  publisher = {Springer},
  year      = {2019},
  doi       = {10.1007/978-3-030-17502-3_5}
}

\clearpage

\appendix
\renewcommand{\theHsection}{\Alph{section}}
\section{Appendix: Exploration Figures}
\label{appendix:exploration}
The following supplementary figures are attached to provide a deeper inspection of the exploratory process of the framework in the main text.

\begin{figure}[htpb]
    \centering
    \includegraphics[width=0.9\linewidth]{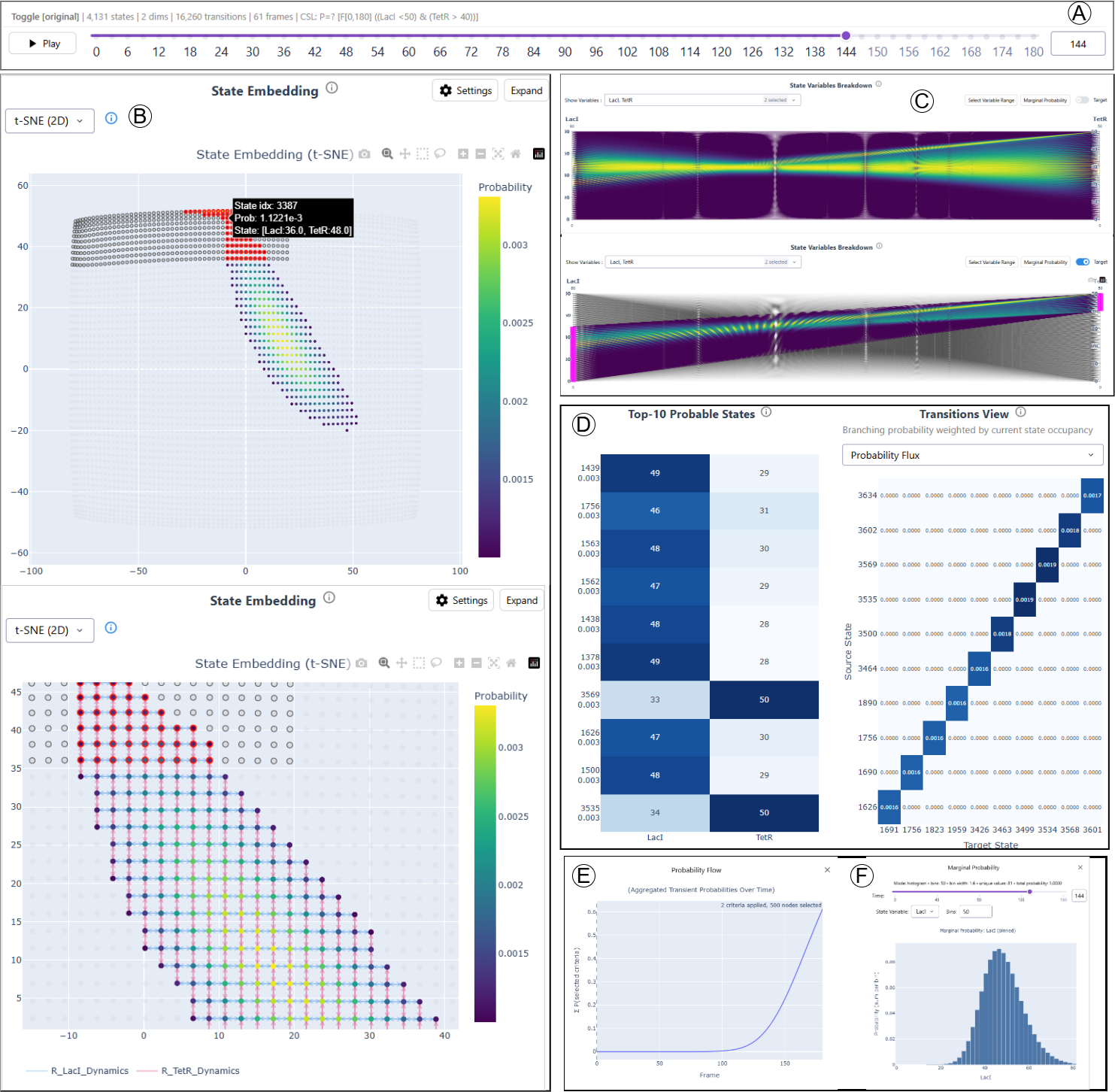}
    \caption{Visual exploration of the Genetic Toggle Switch model. \textbf{(A)} Global timeline executing a 180-timestep CSL query. \textbf{(B)} \textit{Top:} State Embedding (t-SNE) with target states highlighted in red and an active state tooltip. \textit{Bottom:} Localized zoom revealing directed reaction edges. \textbf{(C)} PCPs illustrating variable brushing for \textit{LacI} and \textit{TetR}. \textbf{(D)} Synchronized \textit{Top-10 Probable States} heatmap and \textit{Transitions View} flux matrix. \textbf{(E)} \textit{Probability Flow} chart capturing the temporal surge of selected states. \textbf{(F)} \textit{Marginal Probability} histogram for \textit{LacI} at timestep 144.}
    \label{fig:usecase1}
\end{figure}

\begin{figure}[htpb]
    \centering
    \includegraphics[width=1\linewidth]{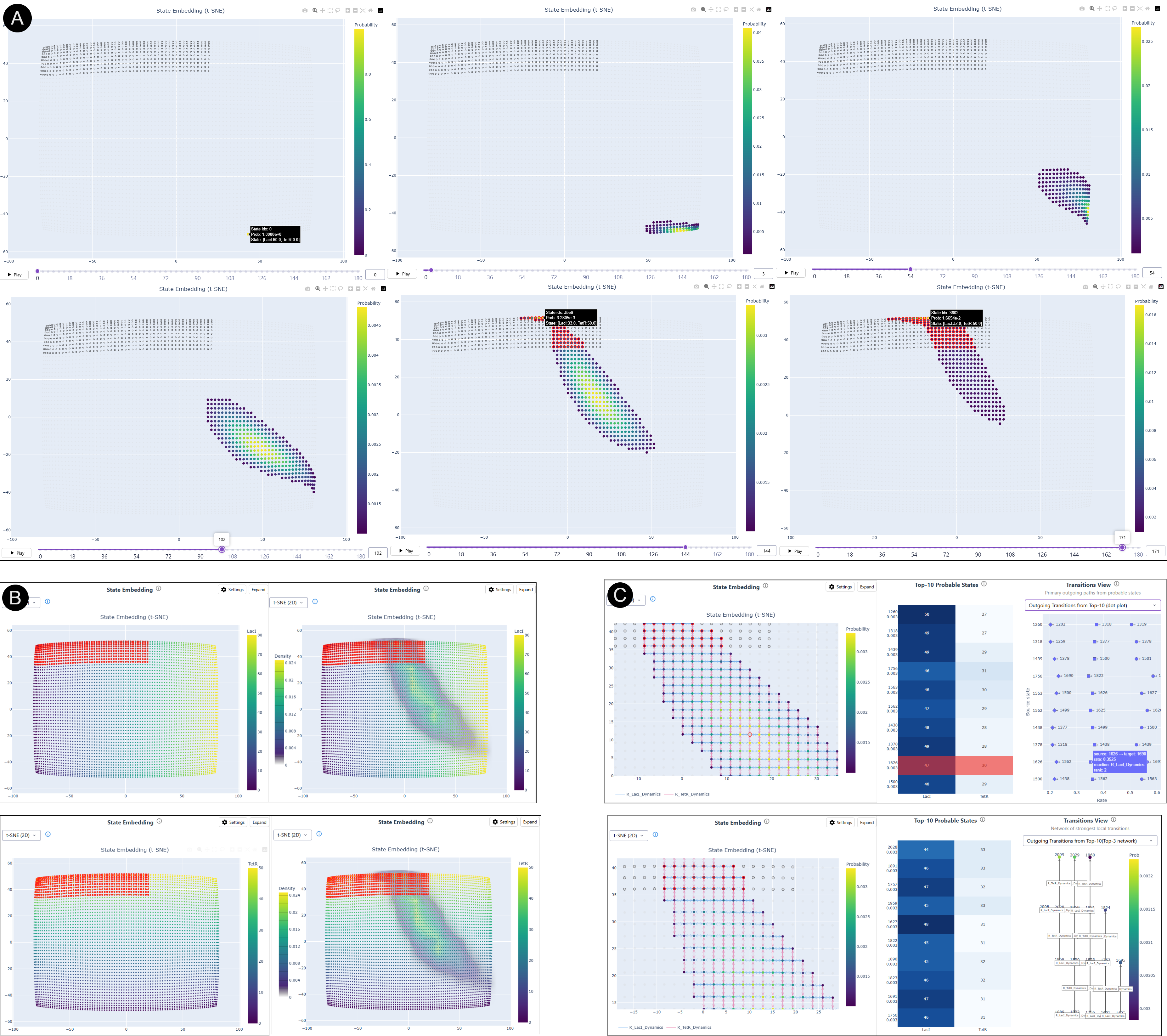}
    \caption{ Related to user scenario described in Sect. \ref{subsec:use_scenario_1} : \textbf{(A)} A time-series progression illustrating the global flow of transient probability mass across the t-SNE embedded state space from the initial state toward the target boundaries \textbf{(B)} Alternative visual encodings demonstrating phenotypic correlation. Nodes are colored by state variables ($LacI$ and $TetR$ concentrations), with a probability density overlay that allows analysts to visually map stochastic flow directly onto the underlying chemical gradients. \textbf{(C)} Localized sub-graph inspection. By isolating a specific spatial cluster, the dashboard updates to reveal the micro-level transition graph and localized probability heatmaps.}
    \label{fig:pmc_user_case_1_appendix}
\end{figure}

\begin{figure}[htpb]
    \centering
    \includegraphics[width=1\linewidth]{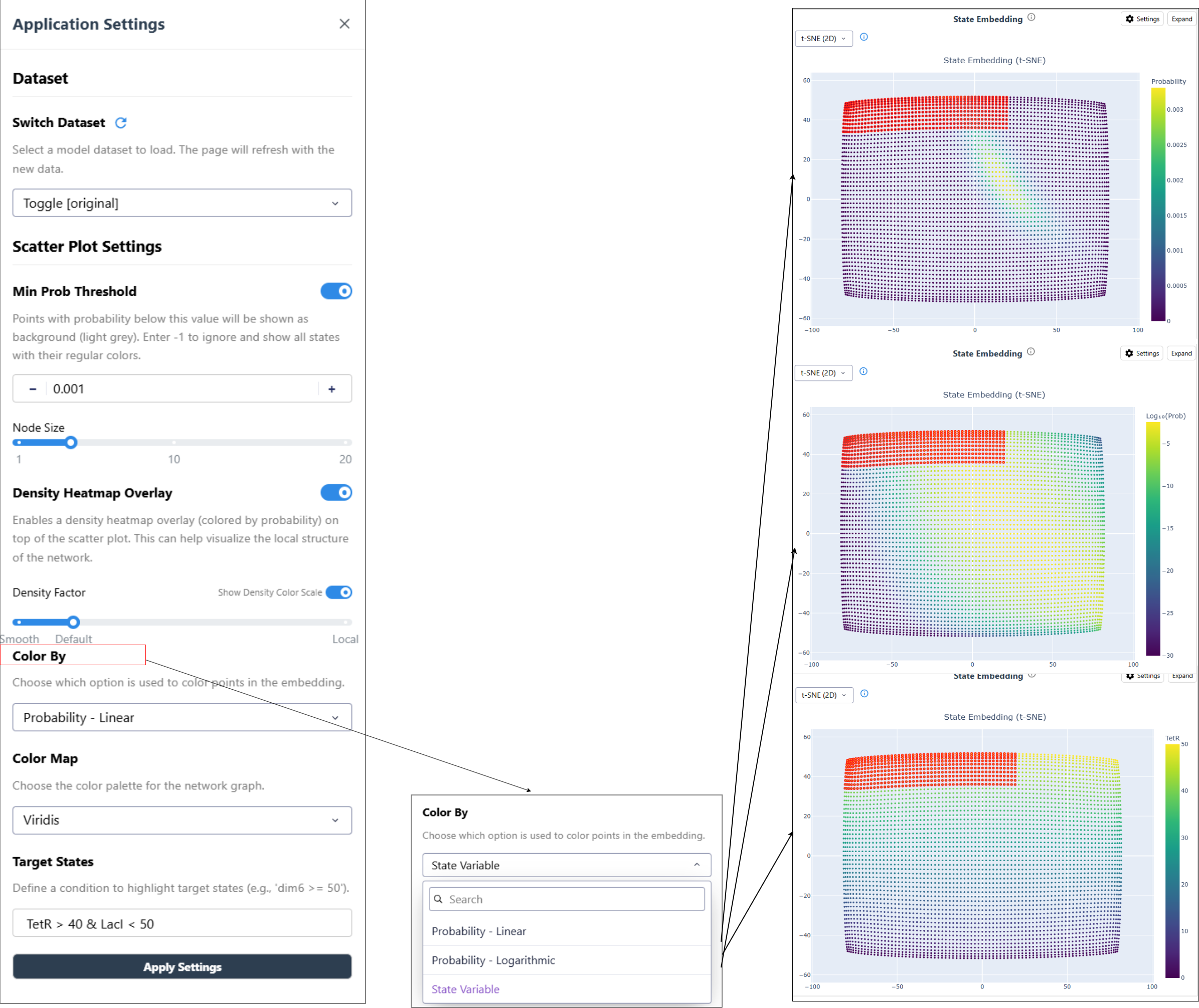}
    \caption{\textbf{Dashboard Configuration and Dynamic Visual Encodings (Sect.\ref{subsec:settings})} The left panel displays\textbf{(A)} the Application Settings menu, allowing  interactively tune network parameters such as probability thresholds, node sizing, and target state definitions. \textbf{(B)} highlights the ``Color By'' functional mapping, which dynamically updates the state embeddings (\textbf{(C)}). (Top) A linear probability scale, (Middle) a logarithmic probability scale ($\log_{10}$) and (Bottom) direct mapping of a specific state variable (e.g., $TetR$ concentration) to the color gradient.}
    \label{fig:settingmenu}
\end{figure}

\clearpage
\clearpage
\section{Appendix: Visualization-Guided Abstraction Refinement for the \textit{Toggle Switch} Model}
\label{appendix:abstraction}

\subsection{Goal and Motivation}

The goal of this case study is to explore how visualization of transient
probability mass can improve our understanding of CTMC dynamics and inspire
better abstraction strategies. By observing where probability mass moves,
accumulates, and crosses important regions of the state space, we can identify
which parts of the model are most important to represent accurately. These
observations can then be used to guide where the abstraction should be refined.

\subsection{Setup}

We consider the genetic toggle switch model\cite{Madsen2014}\cite{gardner2000construction}\cite{Hahn2019QComp}, a bistable gene regulatory network
modeled as a CTMC over two integer-valued molecular counts:
$\mathit{LacI} \in [0,80]$ and $\mathit{TetR} \in [0,50]$.
We write $v=(x,y)$ for the state holding $x$ \textit{LacI} and $y$
\textit{TetR} molecules; the system starts at $v=(60,0)$.
The original fine-grained model has 4{,}131 reachable states.\footnote{The
\textsc{Prism} sources for the original chain and for the abstractions L0,
L1, and L2 are included in the artifact, so that every state count and
every value of $\varphi$ reported in this appendix can be regenerated:
\url{https://zenodo.org/records/22850292}}

Each species has one production and one degradation reaction, and every
reaction updates a \emph{single} species by one molecule: LacI production
gives $(x,y)\to(x{+}1,y)$ and LacI degradation gives $(x,y)\to(x{-}1,y)$,
with the two TetR reactions acting on $y$ in the same way.
Writing $\lambda^{L}_{\uparrow},\lambda^{L}_{\downarrow}$ for the LacI
production and degradation rates and
$\lambda^{T}_{\uparrow},\lambda^{T}_{\downarrow}$ for those of TetR,
\begin{align*}
  \lambda^{L}_{\uparrow}(v)
    &= k\big/\bigl(K+(0.5\,y/(1+\alpha\,\mathit{aTc}))^{2}\bigr),
  &\lambda^{L}_{\downarrow}(v) &= \gamma\,x,\\
  \lambda^{T}_{\uparrow}(v)
    &= k\big/\bigl(K+(0.5\,x/(1+\alpha\,\mathit{IPTG}))^{2}\bigr),
  &\lambda^{T}_{\downarrow}(v) &= \gamma\,y,
\end{align*}
with $k=9.9$, $K=1.99$, $\gamma=0.0075$, $\alpha=0.0496$,
$\mathit{IPTG}=100$, and $\mathit{aTc}=0$; all rates are in
$\mathrm{s}^{-1}$.
Each production rate is repressed by the \emph{other} species, which is
what makes the switch bistable. Setting $\mathit{IPTG}=100$ weakens the
repression of TetR by LacI, whereas $\mathit{aTc}=0$ leaves the
repression of LacI by TetR at full strength, so the chain is driven from
the initial LacI-high state toward the TetR-high state.

The verification property of interest is the bounded reachability probability:
\[
  \varphi \;=\; P_{=?}\!\left[\,F^{[0,180]}\,
    (\mathit{LacI} < 50 \;\wedge\; \mathit{TetR} > 40)\,\right]
\]

This query asks for the probability that, starting from
$(\mathit{LacI},\mathit{TetR})=(60,0)$, the system reaches a state with
$\mathit{LacI}<50$ and $\mathit{TetR}>40$ within $180$ seconds.

The original model yields $\varphi = 0.6299$.
All other times in this appendix are likewise in seconds.

We write $\varphi_{M}$ for the value of this property computed on an
abstract model $M$, and measure the quality of $M$ by the signed
deviation
\[
  \Delta(M) \;=\; \varphi_{M} - \varphi_{\mathrm{original}},
\]
so $\Delta < 0$ means the abstraction underestimates the reachability
probability. When one model is said to improve on another by $p\%$, we
mean that $|\Delta|$ is reduced by that fraction.

Each abstract model is a spatially coarse-grained birth--death CTMC
over a discrete grid. Each retained grid point is a
\emph{state of the abstract CTMC}: it is a molecular-count valuation
kept from the original integer lattice, while the intermediate counts
between neighboring grid points are omitted.
Reusing the original rates $\lambda^{L}_{\uparrow/\downarrow}$ and
$\lambda^{T}_{\uparrow/\downarrow}$ defined above, and writing $s_{L}$
and $s_{T}$ for the per-species step sizes, the abstract transitions are
\begin{align*}
  (x,y)&\to(x\pm s_{L},\,y)
    &&\text{at rate }\lambda^{L}_{\uparrow/\downarrow}(v)/s_{L},\\
  (x,y)&\to(x,\,y\pm s_{T})
    &&\text{at rate }\lambda^{T}_{\uparrow/\downarrow}(v)/s_{T}.
\end{align*}
A \emph{step} is the molecule increment of one abstract jump of that species,
not a firing sequence of the original CTMC.
The two species need not share the same step.

Rate scaling by $1/s$ preserves the average motion of the original CTMC,
but changes how that motion is realized in time.
We illustrate this for LacI; the same argument applies to TetR.

Consider a state $v=(x,y)$ and a sufficiently small time interval $dt$.
In the original CTMC, LacI production changes the LacI count by $+1$
at rate $\lambda^L_{\uparrow}(v)$, while LacI degradation changes it
by $-1$ at rate $\lambda^L_{\downarrow}(v)$.
Let $\Delta x$ denote the change in LacI during $dt$.
To first order in $dt$,
\[
\Pr(\Delta x=+1\mid v)
\approx
\lambda^L_{\uparrow}(v)\,dt,
\]
\[
\Pr(\Delta x=-1\mid v)
\approx
\lambda^L_{\downarrow}(v)\,dt,
\]
and otherwise $\Delta x=0$.

The expected change in LacI during this interval is therefore
\begin{align*}
\mathbb{E}[\Delta x\mid v]
&\approx
(+1)\lambda^L_{\uparrow}(v)\,dt
+
(-1)\lambda^L_{\downarrow}(v)\,dt \\
&=
\bigl(
\lambda^L_{\uparrow}(v)
-
\lambda^L_{\downarrow}(v)
\bigr)dt.
\end{align*}
Thus the local average rate of change, or \emph{drift}, is
\[
b_L(v)
=
\lambda^L_{\uparrow}(v)
-
\lambda^L_{\downarrow}(v).
\]
The drift describes the average direction and speed of motion:
if $b_L(v)>0$, LacI tends to increase locally, while if $b_L(v)<0$,
it tends to decrease.

The variance describes the local stochastic fluctuation around this
average motion. First,
\begin{align*}
\mathbb{E}[(\Delta x)^2\mid v]
&\approx
(+1)^2\lambda^L_{\uparrow}(v)\,dt
+
(-1)^2\lambda^L_{\downarrow}(v)\,dt \\
&=
\bigl(
\lambda^L_{\uparrow}(v)
+
\lambda^L_{\downarrow}(v)
\bigr)dt.
\end{align*}
Since
\[
\operatorname{Var}(\Delta x\mid v)
=
\mathbb{E}[(\Delta x)^2\mid v]
-
\mathbb{E}[\Delta x\mid v]^2,
\]
and the squared mean is of order $dt^2$, it is negligible compared with
the terms of order $dt$ for sufficiently small $dt$.
Hence the local variance rate is
\[
a_L(v)
=
\lambda^L_{\uparrow}(v)
+
\lambda^L_{\downarrow}(v).
\]

Now consider a coarse step size $s_L$.
A single abstract jump changes the LacI count by $s_L$ molecules rather
than one. To preserve the average motion, the corresponding transition
rates are divided by $s_L$:
\[
+s_L
\quad\text{at rate}\quad
\frac{\lambda^L_{\uparrow}(v)}{s_L},
\qquad
-s_L
\quad\text{at rate}\quad
\frac{\lambda^L_{\downarrow}(v)}{s_L}.
\]

Let $\Delta x_{s_L}$ denote the LacI change in the coarse model.
Its expected change over $dt$ is
\begin{align*}
\mathbb{E}[\Delta x_{s_L}\mid v]
&\approx
s_L
\frac{\lambda^L_{\uparrow}(v)}{s_L}dt
-
s_L
\frac{\lambda^L_{\downarrow}(v)}{s_L}dt \\
&=
\bigl(
\lambda^L_{\uparrow}(v)
-
\lambda^L_{\downarrow}(v)
\bigr)dt.
\end{align*}
Therefore, the drift is unchanged:
\[
b_L^{(s_L)}(v)
=
b_L(v).
\]

Intuitively, this happens because each coarse jump is $s_L$ times larger,
but occurs $s_L$ times less frequently:
\[
s_L \times \frac{1}{s_L}=1.
\]
Thus the average direction and speed of motion are preserved.

However, the variance is not preserved. For the coarse model,
\begin{align*}
\mathbb{E}[(\Delta x_{s_L})^2\mid v]
&\approx
s_L^2
\frac{\lambda^L_{\uparrow}(v)}{s_L}dt
+
s_L^2
\frac{\lambda^L_{\downarrow}(v)}{s_L}dt \\
&=
s_L
\bigl(
\lambda^L_{\uparrow}(v)
+
\lambda^L_{\downarrow}(v)
\bigr)dt.
\end{align*}
Hence, the local variance rate becomes
\[
a_L^{(s_L)}(v)
=
s_L\,a_L(v).
\]
The reason is that variance depends on the \emph{square} of the jump size:
\[
s_L^2 \times \frac{1}{s_L}=s_L.
\]
Thus, larger coarse jumps increase the local fluctuation scale even though
the mean motion is unchanged.

The timing of jumps also changes. In the original model, the total rate
of LacI-changing events is
\[
q_L(v)
=
\lambda^L_{\uparrow}(v)
+
\lambda^L_{\downarrow}(v).
\]
After coarse graining, this rate becomes
\[
q_L^{(s_L)}(v)
=
\frac{
\lambda^L_{\uparrow}(v)
+
\lambda^L_{\downarrow}(v)
}{s_L}
=
\frac{q_L(v)}{s_L}.
\]
Therefore, the mean waiting time between LacI-changing events increases
from
\[
\frac{1}{q_L(v)}
\]
to
\[
\frac{s_L}{q_L(v)}.
\]

Intuitively, the original CTMC evolves through many small and frequent
jumps, whereas the coarse CTMC evolves through fewer but larger jumps.
The $1/s_L$ scaling ensures that these two processes have the same local
average motion, but they do not have the same stochastic behavior.
The coarse process waits longer between jumps, and when a jump occurs,
it produces a larger change in the state. Thus, coarse graining preserves
the local mean direction and speed of motion, but not the timing of jumps
or the local fluctuation scale of the original CTMC.

\subsection{Initial Coarse Abstraction (L0)}

We begin with a uniform grid of step size 10 for both dimensions, placing
grid points at $\mathit{LacI} \in \{0,10,20,\ldots,80\}$ and
$\mathit{TetR} \in \{0,10,20,\ldots,50\}$.
The property boundary values $\mathit{LacI} = 50$ and $\mathit{TetR} = 40$
are both exactly on the grid.
This yields $9 \times 6 = 54$ states.

Running PRISM on L0 gives $\varphi = 0.5081$, a deviation of
$\Delta = -0.122$ from the original.

\subsection{First Refinement Round: Boundary-Guided (L0 $\to$ L1)}

\subsubsection{Observations from Visualization}

We load L0 and the original model into the visualization tool and compare
their transient probability distributions at each time step.
At $t = 180\,\mathrm{s}$, two discrepancies stand out clearly.

\textbf{Observation 1: Probability is stuck at high \textit{LacI}.}
In the original model, less than $1.3\%$ of probability mass remains in the
region $\mathit{LacI} \in [60, 80]$ by $t = 180\,\mathrm{s}$, whereas in L0
this region retains $19\%$.
Both figures are read directly off the tool(as shown in Figure-\ref{fig:usecase2}): since a region comprises many
states, the user selects them together (by box- or lasso-brushing the
state embedding, or by entering bounds on the state variables), and the
tool reports the sum of their transient probabilities, which the
probability-flow panel also plots across every time frame.
All percentages in this appendix are such sums.
The discrepancy is explained by the slowed exit rate derived above:
with step size 10, a state in this region is left along the \textit{LacI}
axis at rate
$(\lambda^{L}_{\uparrow}(v)+\lambda^{L}_{\downarrow}(v))/10$, so its mean
holding time is ten times longer than in the original chain.
The drift is unchanged, but the region is now crossed in a few large,
infrequent jumps instead of many small ones, so probability accumulates
at the upper boundary $\mathit{LacI} = 80$ and drains only slowly.

\textbf{Observation 2: The property boundary is unresolved.}
The target region of $\varphi$ is bounded by $\mathit{LacI} < 50$ and
$\mathit{TetR} > 40$. Under the L0 grid of step 10, the two grid points
straddling each threshold lie on \emph{opposite} sides of it:
$\mathit{LacI} = 50$ fails the condition while $\mathit{LacI} = 40$
satisfies it, and $\mathit{TetR} = 40$ fails while $\mathit{TetR} = 50$
satisfies it. The nine intermediate counts on each axis, which exist in
the original chain, have no representative in L0.
Entering the target region is therefore an all-or-nothing single jump
($50 \to 40$ in \textit{LacI}, $40 \to 50$ in \textit{TetR}) rather than
the gradual accumulation of mass just inside the threshold that the
original chain exhibits.
The visualization shows the consequence: at $t = 180\,\mathrm{s}$ the
original model holds $27\%$ of its probability mass in
$\mathit{LacI} \in [41,50]$, while L0 carries only $12\%$ on the single
grid point covering that band. Mass that should already have crossed the
threshold is instead retained on the failing side, which is consistent
with L0 underestimating $\varphi$.

\subsubsection{Refinement Decision}

Based on these observations, we apply non-uniform refinement to the two
identified regions, leaving all other regions at step size 10:

\begin{itemize}
  \item $\mathit{LacI} \in [40, 60]$: step size $10 \to 2$,
        grid points $\{40, 42, 44, \ldots, 60\}$.
        This directly resolves the boundary deficit identified above.
  \item $\mathit{LacI} \in [60, 80]$: step size $10 \to 5$,
        grid points $\{60, 65, 70, 75, 80\}$.
        This speeds up the departure rate from the stuck region by a factor
        of 2 relative to L0.
  \item $\mathit{TetR} \in [30, 50]$: step size $10 \to 2$,
        grid points $\{30, 32, 34, \ldots, 50\}$.
        This resolves the boundary crossing at $\mathit{TetR} = 40$.
\end{itemize}

\textit{How the step sizes are chosen.}
The abstraction is built \emph{manually}. We read the problematic
regions off the visualization, picks a step size for each region by hand,
generates the corresponding PRISM model, and checks it by computing
$\varphi$; there is no automated refinement procedure and no search over
candidate grids. Two considerations govern each choice.

First, a step must place the values that matter on the grid, and near a
property threshold this is the binding constraint. To resolve the crossing at $\mathit{LacI} = 50$, the grid must carry points on both sides of it and
as close to it as possible, so we take the finest non-trivial step,
$s_L = 2$, which yields $48$ on the satisfying side and $50$ on the
failing side; step $1$ would simply reproduce the original chain in that
region. The identical argument fixes $s_T = 2$ around
$\mathit{TetR} = 40$.

Second, where no threshold is involved, we take the \emph{coarsest} step
that still achieves the intended effect because every grid point added to
one axis multiplies against the other and is therefore expensive. In
$\mathit{LacI} \in [60,80]$, the aim is only to shorten the holding time of
the stuck region, and since the exit rate scales as $1/s_L$, halving the
step from $10$ to $5$ already doubles it while adding just two grid points
($\{60,70,80\}$ becomes $\{60,65,70,75,80\}$). Refining the same region to
step $2$ would add eight points for a factor of five, which is not
warranted for a region that should hold almost no probability mass by
$t = 180\,\mathrm{s}$.

The full grids for L1 are:
\begin{align*}
  \mathit{LacI} &: \{0, 10, 20, 30, 40, 42, 44, 46, 48, 50, \\
                & \quad 52, 54, 56, 58, 60, 65, 70, 75, 80\} \quad (19 \text{ points}), \\
  \mathit{TetR} &: \{0, 10, 20, 30, 32, 34, 36, 38, 40, \\
                & \quad 42, 44, 46, 48, 50\} \quad (14 \text{ points}).
\end{align*}

\subsubsection{Result}

L1 has $19 \times 14 = 266$ states and yields $\varphi = 0.5726$.
The deviation reduces to $\Delta = -0.057$, a $53\%$ improvement over L0.

\subsection{Second Refinement Round: Corridor-Guided (L1 $\to$ L2)}

\subsubsection{Observations from Visualization}

We next compare L1 against the original model in the visualization tool,
stepping through successive time frames.
A consistent pattern emerges: the original model's probability mass follows
a structured diagonal path through the 2D state space over time.

\begin{table}[h]
\centering
\caption{Peak probability regions in the original model over time,
         identified by visual inspection. Times are in seconds.}
\label{tab:corridor}
\begin{tabular}{ccc}
\toprule
Time (s) & Peak \textit{LacI} region & Peak \textit{TetR} region \\
\midrule
$30$  & $[75,\,80]$ & $[\phantom{0}5,\,10]$ \\
$60$  & $[70,\,80]$ & $[10,\,15]$ \\
$90$  & $[60,\,70]$ & $[15,\,20]$ \\
$120$ & $[50,\,60]$ & $[20,\,30]$ \\
$150$ & $[40,\,50]$ & $[30,\,40]$ \\
\bottomrule
\end{tabular}
\end{table}

This diagonal band, which runs from
$(\mathit{LacI} \approx 80,\, \mathit{TetR} \approx 5)$ at early times to
$(\mathit{LacI} \approx 45,\, \mathit{TetR} \approx 35)$ at later times,
is the dominant \emph{probability flow corridor} through which nearly all
probability mass passes on its way to the target region.

\textbf{Critical gap in L1.}
At $t = 30\,\mathrm{s}$, the corridor begins at $\mathit{TetR} \approx 5$.
In L1, the $\mathit{TetR}$ grid in $[0, 30]$ uses step size 10, so the
first grid point above $\mathit{TetR} = 0$ is $\mathit{TetR} = 10$.
The value $\mathit{TetR} = 5$ does not exist in L1.
The early portion of the corridor, where LacI and TetR dynamics are tightly
coupled, is therefore not represented.
This misalignment propagates forward in time: the transient distribution in L1
diverges from the corridor seen in the original, and probability arrives at
the target region later and in smaller quantity than it should.

\subsubsection{Refinement Decision}

We refine the $\mathit{TetR}$ grid over the full corridor range $[0, 40]$
from step size 10 to step size 5, introducing the intermediate values
$\{5, 15, 25, 35\}$ that were previously absent.
The $\mathit{LacI}$ grid from L1 is kept unchanged, as its boundary
refinement continues to perform well.

\textit{Why step 5, and what it costs.}
The choice is again made by hand, following the same two considerations as
in the first round. The corridor enters the state space at
$\mathit{TetR} \approx 5$, so the grid must carry a point near $5$; among
the steps that divide the corridor range $[0,40]$, step $5$ is the
coarsest one that does, and it introduces exactly $\{5,15,25,35\}$.
Step $2$ would also cover the corridor, but it would place $21$ points in
$[0,40]$ alone and inflate the model far beyond L1.

We deliberately hold the state count fixed at $266$ so that L2 can be
compared with L1 at equal cost, which means the four points added in
$[0,40]$ must be paid for elsewhere on the same axis. They are paid for by
coarsening $\mathit{TetR} \in [30,40]$ from step $2$ back to step $5$,
which removes $\{32,34,36,38\}$. This is safe because the crossing at
$\mathit{TetR} = 40$ itself remains resolved at step $2$: the points $40$
and $42$ are both retained, so only the \emph{approach} to the threshold
is coarsened, not the threshold crossing that Observation 2 identified.
The comparison between L1 and L2 is therefore a pure reallocation of a
fixed budget of grid points, not a refinement that buys accuracy with
extra states.

The full grids for L2 are:
\begin{align*}
  \mathit{LacI} &: \{0, 10, 20, 30, 40, 42, 44, 46, 48, 50, \\
                & \quad 52, 54, 56, 58, 60, 65, 70, 75, 80\} \quad (19 \text{ points, same as L1}), \\
  \mathit{TetR} &: \{0, 5, 10, 15, 20, 25, 30, 35, 40, \\
                & \quad 42, 44, 46, 48, 50\} \quad (14 \text{ points}).
\end{align*}

\subsubsection{Result}

L2 has $19 \times 14 = 266$ states, which is identical to L1, and yields
$\varphi = 0.6242$.
The deviation reduces to $\Delta = -0.006$, a $90\%$ improvement over L1
and a $95\%$ improvement over L0.

\subsection{Summary}

\begin{table}[h]
\centering
\caption{Refinement progression for the Toggle Switch model.}
\label{tab:results}
\begin{tabular}{lrrrl}
\toprule
Model & States & $\varphi$ & $\Delta$ & Basis for refinement \\
\midrule
Original &  4{,}131 & 0.6299 & $0$ & Reference model \\
L0       &       54 & 0.5081 & $-0.122$ & Coarse starting point \\
L1       &      266 & 0.5726 & $-0.057$ & Boundary region identified by visualization \\
L2       &      266 & 0.6242 & $-0.006$ & Probability corridor identified by visualization \\
\bottomrule
\end{tabular}
\end{table}

Starting from a 54-state coarse abstraction with $\Delta = -0.122$,
two rounds of visualization-guided refinement reduce the error to
$\Delta = -0.006$, achieving a reduction of $95\%$, while holding the state count to 266. Each refinement decision is directly motivated by a specific visual pattern
observed in the transient probability comparison:
boundary deficit in the first round, and corridor misalignment in the second.

\subsection{Supplementary figures}
\begin{figure}[htpb]
    \centering
    \includegraphics[width=0.9\linewidth]{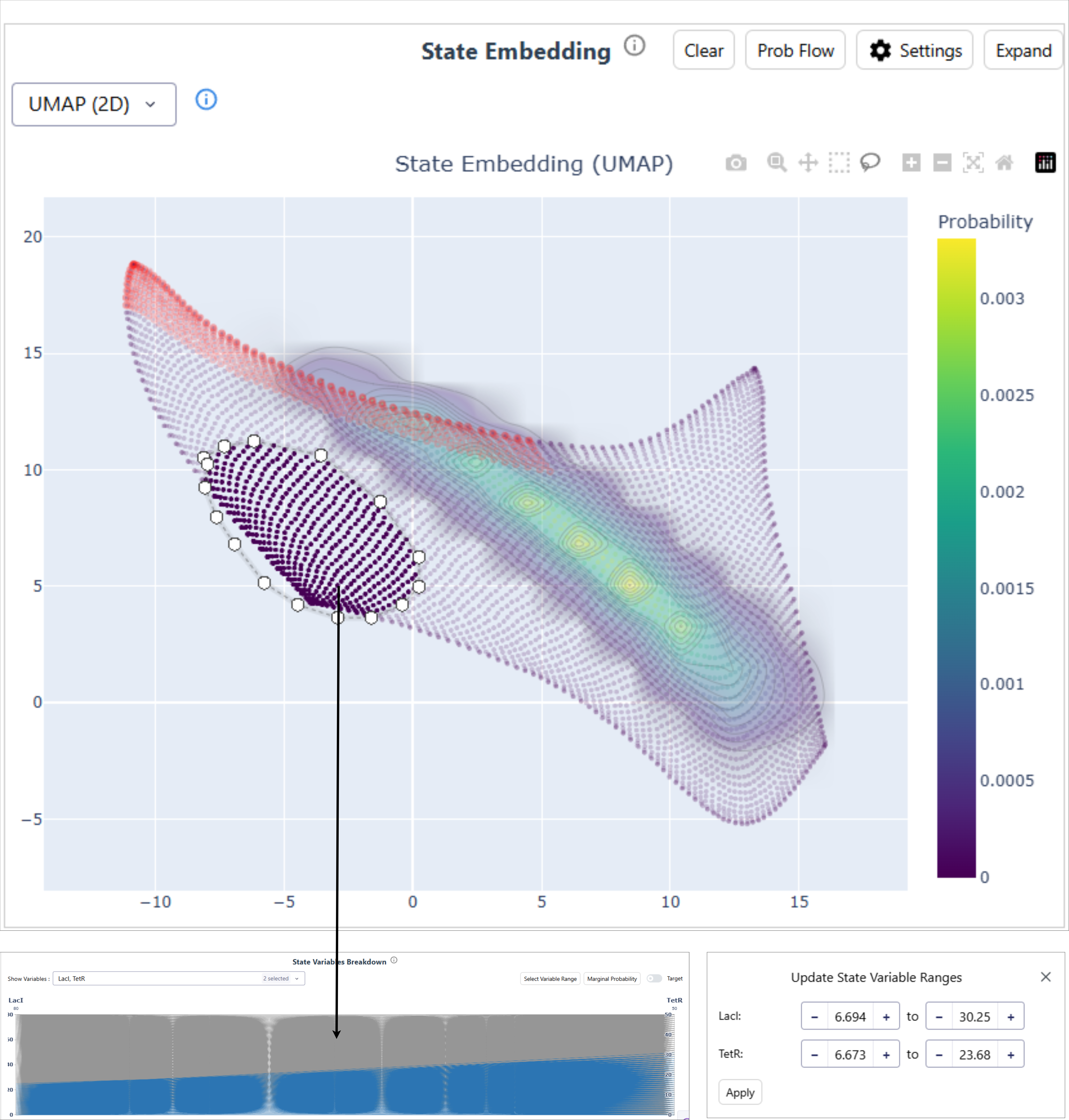}
    \caption{ Related to user scenario described in Sect. \ref{subsec:use_scenario_2} : Illustrates the identification of structural redundancies via bi-directional linking. By isolating low-probability regions in the state-space manifold, the user can identify localized state variable bounds (e.g., for \textit{LacI} and \textit{TetR}) for targeted state lumping, reducing state-space size without compromising global flow fidelity.}
    \label{fig:pmc_user_case_2_appendix}
\end{figure}

\end{document}